\documentclass[conference]{IEEEtran}
\IEEEoverridecommandlockouts
\usepackage{cite}
\usepackage{amsmath,amssymb,amsfonts}
\usepackage{algorithmic}
\usepackage{algorithm}
\usepackage{graphicx}
\usepackage{textcomp}
\usepackage{xcolor}
\usepackage{booktabs}
\usepackage{multirow}
\usepackage{url}
\usepackage{tikz}
\usetikzlibrary{arrows.meta,positioning,calc,fit,shapes.misc}
\usepackage[hidelinks]{hyperref}

\newcommand{\sys}{StayPut}

\newcommand{\para}[1]{\smallskip\noindent\textbf{#1}}
\newcommand{\keep}{\textsc{keep}}
\newcommand{\pf}{\textsc{prefetch}}
\newcommand{\stream}{\textsc{stream}}
\newcommand{\recomp}{\textsc{rebuild}}

\begin{document}
\bstctlcite{IEEEexample:BSTcontrol}

\title{\sys{}: Activation Offloading on CPU--GPU Superchips Under Write-Out, CPU and Read-Back Limits}

\author{\IEEEauthorblockN{
Xun Zhou,
Zhufan Gu,
Hui Feng
}}

\maketitle

\begin{abstract}
CPU--GPU superchips such as GH200 and GB200 connect the GPU to up to 480\,GB of LPDDR5X through NVLink-C2C at 450\,GB/s per direction, so swapping saved activations to host memory looks free. We test this with an analytical event-driven model of three Transformers at 8K--128K tokens per micro-batch and HBM capacity on four platforms, and find three limits. The device-to-host engine must write activations out during the forward pass; long sequences let a GH200 GPU, even one of a quad node with 170\,GB/s copy engines, free them all in time, while a GB200 GPU, which shares its link, frees 0.38--1.00 of them, like an H100 on PCIe. With model states offloaded, the CPU's Adam step sits between the last gradient of one step and the first forward op of the next: half a Grace needs 2.08\,s for Llama-13B, up to 6.1$\times$ a GB200 GPU's backward pass, so the GPU must keep the optimizer of the lowest layers at 5.1\,GB of HBM each. A prefetched tensor needs its full size in HBM, which streaming to compute-bound consumers avoids. \sys{} sizes write-outs to the forward pass, recomputes the rest, streams where it pays and chooses the optimizer split jointly with the activation plan. With states in HBM, planned offloading keeps 97.7--100\% on superchips (99.7\% or more, whole-layer offloading included, where the host holds the offloaded bytes), recomputation 82.1--99.9\% and managed memory 58.3--98.0\%, and planned offloading trains up to 4.0$\times$ longer sequences than recomputation there. With states offloaded on a GB200 GPU, the joint split keeps 97.2--100\% where a split sized for model states alone leaves no HBM for Llama-13B's activations at 8K tokens, and gains up to 2.8 points at small accumulation; serving the CPU before the copy engines at the LPDDR5X would add up to 7.7 points on a GH200 and 1.6 on a GB200 GPU. At real capacity on superchips, streaming adds at most 0.3 points and host-memory planning at most 2.0.
\end{abstract}


%% ===================================================================
\section{Introduction}
\label{sec:intro}

Saved activations dominate the memory of Transformer training~\cite{korthikanti2023reducing}, and they grow linearly with the sequence length while model states do not. When they exceed device memory, systems swap them to host memory and prefetch them before their backward use~\cite{rhu2016vdnn,huang2020swapadvisor,peng2020capuchin}, or drop and recompute them~\cite{chen2016sublinear,jain2020checkmate,kirisame2021dtr}. On PCIe-attached GPUs the balance moved toward recomputation, because GPU compute grew much faster than the host link; planners such as Capuchin~\cite{peng2020capuchin} swap only what fits into idle link time.

Superchips change the numbers. NVIDIA's GH200 places a Hopper GPU next to a 72-core Grace CPU and 480\,GB of LPDDR5X, joined by NVLink-C2C at 450\,GB/s per direction~\cite{nvidia2023gh200}; a GB200 superchip attaches two Blackwell GPUs to one Grace and its C2C link~\cite{nvidia2024gb200}. Measured copy bandwidth on a GH200 is 375\,GB/s host-to-device and 297\,GB/s device-to-host~\cite{schieffer2024gracehopper}, 6--7.5$\times$ PCIe~5.0. Systems respond by offloading more: NeMo offloads the activations of a configurable number of layers~\cite{nvidia2025nemooffload}, SuperOffload moves the optimizer and its states to the Grace side~\cite{lian2025superoffload}, and managed memory oversubscribes HBM transparently~\cite{lin2025understanding}.

We ask when activation offloading on a superchip is free and what a planner must know when it is not. We model one sequence of 8K--128K tokens per micro-batch at real HBM capacity, on an H100 on PCIe~5.0, a GH200, one GPU of a quad-GH200 node and one GPU of a GB200 (Section~\ref{sec:setup}), and find three limits:
\begin{itemize}
\item \textbf{The forward write-out rate.} Only bytes copied out before the forward pass ends lower the peak. The device-to-host (D2H) engine of a GH200 frees every saved byte of our long-sequence workloads in time, and so does a quad-node GH200 GPU, whose copy engines deliver 170\,GB/s~\cite{nvidia2024gracetuning}; a GB200 GPU, which shares the link with its sibling, frees 0.38--1.00 of them, and an H100 on PCIe 0.40--1.00.
\item \textbf{The CPU's critical path.} With model states offloaded, the lowest layers' gradients are completed last in the backward pass and their parameters are needed first in the next forward pass. Half a Grace needs 2.08\,s for the Adam step of Llama-13B, 2.5$\times$ a GB200 GPU's backward pass at 16K tokens, so the GPU must keep the optimizer of the lowest layers at 5.1\,GB of HBM each, and that HBM comes out of the activation budget.
\item \textbf{The HBM that read-back needs.} A prefetched tensor occupies its full size before its backward use; a compute-bound backward kernel that reads it once in token order can stream it through a small window.
\end{itemize}

\sys{} is a planner built on these limits. From one measured step it (i)~fills the write-out budget, (ii)~chooses per tensor between a whole prefetch and a chunked stream, (iii)~covers the rest with the cheapest recomputation, (iv)~replays the plan and repairs what the static passes miss, and (v)~chooses the number of GPU-resident optimizer layers around these passes, jointly with the activation plan. Our contributions:
\begin{itemize}
\item A budget model for activation offloading on superchips: the write-out fraction $f_{out}$, the CPU's critical path with an offloaded optimizer and its HBM price, and per-consumer stream thresholds (Section~\ref{sec:budgets}).
\item The \sys{} planner and its runtime (Section~\ref{sec:design}).
\item An evaluation at real capacity (Sections~\ref{sec:setup}--\ref{sec:results}). With model states in HBM, planned offloading keeps 97.7--100\% on superchips while recomputation alone keeps 82.1--99.9\%; planning matters on PCIe, on small hosts and for the longest trainable sequence. With states offloaded, the optimizer split decides on a GB200 GPU; streaming and host-memory planning add at most 0.3 and 2.0 points on superchips at real capacity (Section~\ref{sec:discussion}).
\end{itemize}

%% ===================================================================
\section{Three Limits}
\label{sec:budgets}

\subsection{Setting}
The forward pass saves one tensor per operator; the backward pass consumes them in reverse order, so the footprint peaks at the boundary. With FlashAttention~\cite{dao2024flashattention2} a GPT-style layer saves 34 bytes per token per hidden unit in BF16~\cite{korthikanti2023reducing}. A saved tensor $t$ of $s_t$ bytes, whose size and lifetime an object-level profiler such as DrGPUM~\cite{lin2023drgpum} records, can be kept, written out to host memory and read back, or dropped and rebuilt from its inputs at cost $c_t$ (its producer's time); $\rho_t=c_t/s_t$ is the rebuild cost per byte. The activation budget $M$ is what HBM leaves after model states and a 3\,GB reserve for the CUDA context, communication buffers and allocator slack; $P$ is the activation peak without offloading.

On a superchip the host memory is LPDDR5X behind the C2C link: the GPU's copy engines write to it at $W_{d2h}$ and read from it at $W_{h2d}$, and the CPU reads and writes it for its own work. We write $B_{mem}$ for the LPDDR5X bandwidth available to one GPU and its CPU work (Table~\ref{tab:platforms}). The GH200 values are measurements~\cite{schieffer2024gracehopper}. NVIDIA's tuning guide reports 295\,GB/s D2H on a single GH200 but about 170\,GB/s on Grace-Hopper/Blackwell x4 nodes, where more copy engines are reserved for GPU-to-GPU NVLink~\cite{nvidia2024gracetuning}; Fusco et al.'s 169.6\,GB/s on a quad-GH200 node~\cite{fusco2024datamovement} matches the latter, so we model a quad-node GPU separately, with their 415.7\,GB/s host-to-device rate and 120\,GB of usable LPDDR5X. On GB200 the 900\,GB/s C2C link of the Grace is shared by its two GPUs~\cite{nvidia2024forumgb200}; we give each GPU half of it at GH200's sustained fractions, half of the 512\,GB/s LPDDR5X at GH200's STREAM fraction, half of the Grace cores, and half of the superchip's dense BF16 peak~\cite{nvidia2024gb200}. That $B_{mem}$ is an upper estimate: the NVL72 rack lists 14\,TB/s of LPDDR5X for 36 Grace CPUs~\cite{nvidia2024gb200}, about 194\,GB/s per GPU.

\begin{table}[t]
\centering
\caption{Modeled platforms: peak dense BF16 TFLOPS, HBM bandwidth (TB/s) and capacity (GB), sustained copy bandwidth per direction (GB/s), host-memory bandwidth $B_{mem}$ and capacity per GPU (GB/s, GB), and the stream thresholds of a GEMM and of the FlashAttention backward kernel (FLOP per byte, Eq.~\ref{eq:beta}).}
\label{tab:platforms}
\footnotesize
\setlength{\tabcolsep}{2.0pt}
\begin{tabular}{@{}lrrrrrr@{}}
\toprule
Platform & TFLOPS & HBM & $W_{d2h}$/$W_{h2d}$ & $B_{mem}$ & host & $\beta_{gemm}$/$\beta_{fa}$ \\
\midrule
H100-PCIe & 756 & 2 / 80 & 50 / 50 & 300 & 256 & 10,584 / 6,350 \\
GH200 & 989 & 4 / 96 & 297 / 375 & 486 & 480 & 1,846 / 1,108 \\
GH200 x4 & 989 & 4 / 96 & 170 / 415.7 & 486 & 120 & 1,665 / 999 \\
GB200/GPU & 2,500 & 8 / 186 & 148.5 / 187.5 & 249 & 240 & 8,667 / 5,067 \\
\bottomrule
\end{tabular}
\end{table}

\subsection{Limit 1: the forward write-out rate}
\begin{figure}[t]
\centering
\includegraphics[width=\columnwidth]{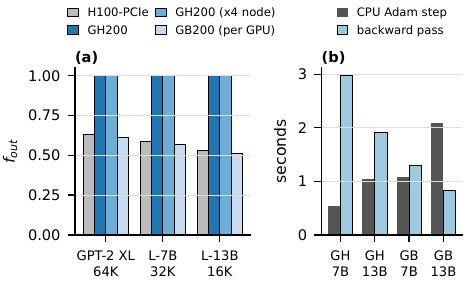}
\caption{(a) Fraction of saved activations the D2H engine can write out during the forward pass (Eq.~\ref{eq:fout}) at each workload's middle sequence length. (b) The CPU's Adam step for all parameters against one backward pass, Llama-7B at 32K and Llama-13B at 16K tokens.}
\label{fig:motiv}
\end{figure}

A write-out frees HBM only when it completes, and the peak occurs at the end of the forward pass, so the D2H engine can free at most $W_{d2h}\,T_F$ bytes before the peak, where $T_F$ is the forward time. With $A$ saved bytes,
\begin{equation}
f_{out}=\min\!\left(1,\ \frac{W_{d2h}\,T_F}{A}\right),
\label{eq:fout}
\end{equation}
and offloading alone reaches the budget only if $1-M/P\le f_{out}$. $A$ grows linearly with the sequence length $s$ and $T_F$ faster, because attention's FLOPs grow with $s^2$, so long sequences raise $f_{out}$. At every point we sweep, $f_{out}=1$ on a GH200 and on a quad-node GPU (Fig.~\ref{fig:motiv}a), even at 170\,GB/s: Llama-13B at 16K tokens needs 125\,GB/s. A GB200 GPU runs the forward pass 2.3$\times$ faster behind half the link and reaches 0.38--1.00, close to the PCIe H100's 0.40--1.00. Whatever does not fit must be kept or recomputed.

\subsection{Limit 2: the CPU's critical path}
SuperOffload~\cite{lian2025superoffload} keeps FP32 master weights and Adam moments in LPDDR5X; when the backward pass completes a gradient bucket, the GPU casts it to FP32 and copies it to the host, the CPU runs Adam on it while the backward pass continues, and the FP32 parameters are copied back. With gradient accumulation over $G$ micro-batches, gradients accumulate in a BF16 buffer on the GPU and only the last micro-batch of an optimizer step copies them. Per parameter, Adam on the CPU reads the gradient, master weight and two moments (16\,B) and writes weight and moments (12\,B); GraceAdam takes 0.160\,s for 2\,B parameters~\cite{lian2025superoffload}, which by our derivation is $28\times2\cdot10^{9}/0.16\approx350$\,GB/s of LPDDR5X demand.

The CPU has slack for the upper layers, whose gradients arrive early, but none for the lowest: their gradients are completed last in the backward pass and their parameters are needed first in the next forward pass. SuperOffload keeps the last buckets' optimizer on the GPU~\cite{lian2025superoffload}. In HBM that costs 16\,B per parameter (FP32 master weight, two moments, FP32 gradient), 5.1\,GB per Llama-13B layer, which the activation budget loses. How many layers must stay depends on the CPU's step against the backward pass (Fig.~\ref{fig:motiv}b): on a GH200 the full step takes 0.06--1.32$\times$ a backward pass across our configurations, on a GB200 GPU, whose half of the Grace runs Adam at 175\,GB/s, 0.27--6.1$\times$. Accumulation amortizes the boundary, because only one micro-batch in $G$ waits, but leaves its HBM price in every micro-batch.

The host memory is also a shared bandwidth. Both copy directions together exceed $B_{mem}$ on a GH200 (672 against 486\,GB/s), and during the boundary the CPU's 350\,GB/s competes with them; activation copies then slow the CPU's step and lengthen the wait. Outside the boundary the LPDDR5X carries only activations: writing out and reading back every saved byte takes 0.06--0.19 of a GH200 step's LPDDR5X capacity and 0.28--0.87 on a GB200 GPU.

\subsection{Limit 3: HBM for the read-back}
\begin{figure}[t]
\centering
\includegraphics[width=\columnwidth]{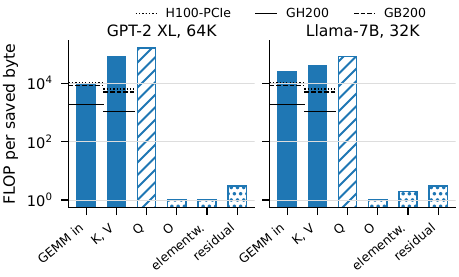}
\caption{FLOP per saved byte of each backward consumer, median over layers, against the per-consumer stream thresholds (Eq.~\ref{eq:beta}): lines give each platform's GEMM threshold over GEMM inputs and FlashAttention threshold over K and V. Bars: solid, free on GH200; dotted, chunkable at link speed; hatched, Q, not streamable. O is drawn at the intensity of its slowest reader, FlashAttention's $D$ precompute (about 1 FLOP/B); the output projection's weight gradient also reads it.}
\label{fig:intensity}
\end{figure}

A swapped tensor is normally copied back whole before its first backward consumer starts~\cite{rhu2016vdnn,huang2020swapadvisor}, so it needs $s_t$ bytes of HBM for the whole lead time. A backward kernel that reads a saved tensor once in token order can instead run in token chunks and fetch each chunk just in time into a two-slot window of $2C$ bytes: a weight-gradient GEMM $dW=X^{\top}dY$ walks the token dimension, so a token chunk of $X$ is needed only while its rows are reduced, and the FlashAttention-2 backward kernel loads each K and V block once in its outer loop~\cite{dao2024flashattention2}. A chunk fetch hides behind the chunk's compute when consumer $k$'s FLOPs per streamed byte exceed
\begin{equation}
\beta_k=\frac{\eta_k P_{peak}}{W_{h2d}},
\label{eq:beta}
\end{equation}
with $\eta_k$ its sustained math efficiency: 1,846 for a GEMM and 1,108 for FlashAttention backward on a GH200 (Table~\ref{tab:platforms}). Fig.~\ref{fig:intensity} places the saved tensors against these lines. Inputs of linear layers have $I=2N$ FLOP per byte, $N$ the output width. K and V have $I\approx1.25\,s$ for causal attention, above every threshold at our sequence lengths. Causality skews the work per chunk: K/V chunk $c$ of $n$ interacts with the queries at or after it, $2(n-c-0.5)/n^2$ of the kernel's work. We call consumers above their threshold \emph{free}. Consumers below it, and memory-bound ones (norms, GeLU, SwiGLU, dropout, the residual stream, and the $D=\mathrm{rowsum}(dO\circ O)$ precompute, which is the only reader of $O$ inside the FlashAttention-2 backward kernel), can chunk a stream but then run at $W_{h2d}$ (\emph{slow}). Q is re-read once per K/V block, so a stream would multiply its traffic (\emph{no}). A stream also pays only for tensors larger than its window: a tensor of at most $2C$ bytes needs less lead memory as a prefetch.

\subsection{The three limits for Llama-13B on a GB200 GPU}
\label{sec:budget-example}
Llama-13B saves 108.5\,GB per 16K-token micro-batch; on a GB200 GPU its forward pass takes 375\,ms and its backward pass 826\,ms, and with states offloaded an optimizer step has $G=32$ micro-batches.
\emph{Write-out.} At 148.5\,GB/s the D2H engine moves 55.6\,GB before the forward pass ends, $f_{out}=0.51$.
\emph{CPU.} The CPU needs 2083\,ms for all 13.02\,G parameters, 51\,ms per layer. With every layer's optimizer on the CPU, the first micro-batch of each step waits 1509\,ms for parameters, 3.9\% of the step. Hiding the CPU's step in a step without activation traffic, SuperOffload's condition for its split~\cite{lian2025superoffload}, takes the optimizer of the lowest 20 layers on the GPU.
\emph{HBM.} The GPU holds BF16 weights and the gradient buffer, 52.1\,GB, which leaves 130.9\,GB for a 109.2\,GB activation peak; every GPU-resident optimizer layer takes 5.1\,GB of it and the input embedding 2.6\,GB more, so that states-only split leaves 26.8\,GB. At 187.5\,GB/s the backward pass could read back 154.9\,GB, 1.43$\times$ what was saved, so the read-back link has slack.
The binding limit is the CPU, and through the split, HBM.

%% ===================================================================
\section{\sys{}}
\label{sec:design}

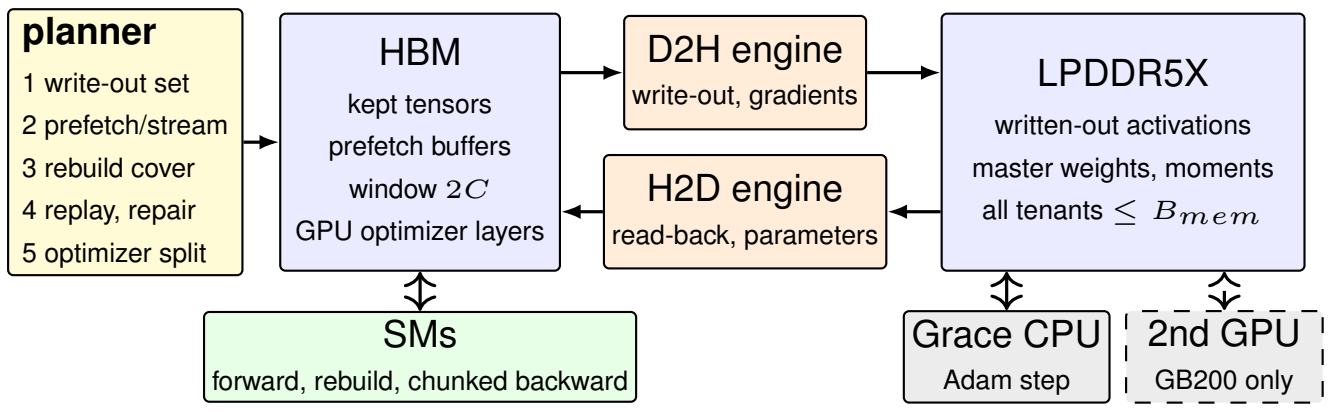
\begin{figure}[t]
\centering
\begin{tikzpicture}[font=\sffamily\scriptsize,
  box/.style={draw, rounded corners=1pt, align=center, inner sep=1.5pt},
  arr/.style={-{Latex[length=1.3mm]}, semithick}]
  \node[box, fill=yellow!20, minimum width=1.55cm, minimum height=1.7cm, align=left] (pl) at (0.85,0)
    {\textbf{planner}\\[1pt]\tiny 1 write-out set\\\tiny 2 prefetch/stream\\\tiny 3 rebuild cover\\\tiny 4 replay, repair\\\tiny 5 optimizer split};
  \node[box, fill=blue!8, minimum width=1.85cm, minimum height=1.7cm] (hbm) at (2.8,0)
    {HBM\\[1pt]\tiny kept tensors\\\tiny prefetch buffers\\\tiny window $2C$\\\tiny GPU optimizer layers};
  \node[box, fill=orange!15, minimum width=1.6cm, minimum height=0.75cm] (d2h) at (4.95,0.46)
    {D2H engine\\\tiny write-out, gradients};
  \node[box, fill=orange!15, minimum width=1.6cm, minimum height=0.75cm] (h2d) at (4.95,-0.46)
    {H2D engine\\\tiny read-back, parameters};
  \node[box, fill=blue!8, minimum width=2.4cm, minimum height=1.7cm] (lp) at (7.45,0)
    {LPDDR5X\\[1pt]\tiny written-out activations\\\tiny master weights, moments\\\tiny all tenants $\le B_{mem}$};
  \node[box, fill=green!10, minimum width=1.85cm] (sm) at (2.8,-1.42)
    {SMs\\\tiny forward, rebuild, chunked backward};
  \node[box, fill=gray!15, minimum width=1.15cm] (cpu) at (6.68,-1.42)
    {Grace CPU\\\tiny Adam step};
  \node[box, fill=gray!15, dashed, minimum width=1.3cm, inner xsep=2.5pt] (g2) at (8.12,-1.42)
    {2nd GPU\\\tiny GB200 only};
  \draw[arr] (pl.east) -- (hbm.west);
  \draw[arr] (hbm.east|-d2h) -- (d2h.west);
  \draw[arr] (d2h.east) -- (lp.west|-d2h);
  \draw[arr] (lp.west|-h2d) -- (h2d.east);
  \draw[arr] (h2d.west) -- (hbm.east|-h2d);
  \draw[arr, <->] (sm.north) -- (hbm.south);
  \draw[arr, <->] (cpu.north) -- (cpu.north|-lp.south);
  \draw[arr, <->, dashed] (g2.north) -- (g2.north|-lp.south);
\end{tikzpicture}
\caption{The resources \sys{} budgets. HBM holds activations and the GPU-resident optimizer layers; the LPDDR5X is shared by both copy engines, the CPU's Adam step and, on GB200, a second GPU.}
\label{fig:overview}
\end{figure}

\sys{} turns the limits into a plan, computed once per job, and a runtime that executes it (Fig.~\ref{fig:overview}). It assigns every saved tensor one of four actions. \keep{} leaves it in HBM. \pf{} writes it out during the forward pass and copies it back whole, earliest deadline first, once memory allows. \stream{} writes it out and reads it back in chunks of $C$ bytes (64\,MB by default) through a two-slot window as its consumer runs in token chunks. \recomp{} drops it after its last forward reader and rebuilds it before its backward use. With states offloaded, the plan also fixes $k$, the number of lowest layers whose optimizer runs on the GPU.

\para{Inputs.} The planner needs no unlimited-HBM run. Framework hooks record the operator sequence and every forward, backward and rebuild kernel time in one fully checkpointed step, or, where even that does not fit, in the same step of the model truncated to a few of its identical layers; the memory profiler records each saved tensor's size and lifetime; microbenchmarks give $W_{d2h}$, $W_{h2d}$ (nvbandwidth) and $B_{mem}$ (STREAM); one timed optimizer step gives the CPU's Adam rate. From these the planner's event model predicts the all-kept step and its host profile $B(t)$, the CPU's demand and the model-state copies over the step in 200 bins; $B(t)$ differs from an idle host only when the optimizer runs every micro-batch ($G=1$).

\begin{algorithm}[t]
\caption{\sys{} planner for budget $M$}
\label{alg:plan}
\begin{algorithmic}[1]
\small
\REQUIRE measured step; $M$; copy rates or $B(t)$; chunk $C$
\STATE $D \leftarrow P - M\ (+2C$ with streaming$)$ \hfill \textit{deficit at the peak}
\STATE \textbf{Pass 1} (write-out): for $t$ by decreasing $\rho_t\, r_t$, $r_t$ the D2H rate at $t$'s production: add $t$ to $S$ if FIFO copies of $S$ end before $(1-g)T_F$ and the host has room; stop when $\sum_{S}s_t\ge D$
\STATE \textbf{Pass 2} (read-back): $t\in S$ is \stream{} if $s_t\ge2C$, every consumer $k$ is free and its two-slot pipeline, with its per-chunk work, stays within 3\% of its time; else \pf{}
\STATE \textbf{Pass 3} (rebuild): while the static memory profile exceeds $M$ at some op: \recomp{} the resident tensor with the smallest $c_t/\min(s_t,\mathrm{excess})$; a streamed rebuild source becomes \pf{}
\STATE \textbf{Pass 4} (replay): simulate the optimizer step; repair late prefetches, stream waits, forward stalls behind the write-out queue and parameter waits beyond the all-kept step's; re-run Pass~3; keep the fastest of $\le 6$ rounds; if the plan does not fit, re-plan for $0.99M, 0.98M, 0.96M, 0.93M, 0.90M, 0.85M, 0.80M$
\STATE if Pass 3 cannot cover $M$: stream every \pf{} tensor whose consumers can chunk it and cover again
\STATE candidates: \{stream, no stream\} $\times$ \{$B(t)$, average rates\} and recomputation alone (Pass 3); return the fastest
\STATE \textbf{Pass 5} (split, states offloaded): run lines 1--7 for $k$ on a coarse grid, $M_k=M_0-16\,\mathrm{B}\cdot$(parameters of the lowest $k$ layers and, if $k\ge1$, the input embedding), then for the neighbors of the best $k$; return the fastest
\end{algorithmic}
\end{algorithm}

\para{Pass 1: spend the write-out budget.}
Candidates are ordered by their value per second of D2H engine time, $\rho_t\, r_t$: the rebuild cost per byte they save times the copy rate the engine gets when they are produced; block inputs and the residual stream, which no single operator rebuilds, rank first. A tensor is admitted only if the FIFO schedule of all admitted copies, each starting at its producer's end, ends before $(1-g)T_F$ with $g=3\%$, and the offloaded bytes fit the host memory left by the optimizer states.

\para{Pass 2: prefetch or stream.}
A written-out tensor becomes \stream{} if it is larger than the window, every consumer is free (Eq.~\ref{eq:beta}), and a two-slot pipeline model of that consumer, with its whole stream set, chunk fetches at the read-back rate and the per-chunk work (uniform for GEMMs, $2(n-c-0.5)/n^2$ for causal attention), finishes within 3\% of the consumer's time. For uniform chunks the condition reduces to Eq.~\ref{eq:beta}. Everything else is a \pf{}.

\para{Pass 3: rebuild the rest.}
A static profile walks the task list and sums kept tensors, written-out tensors until their FIFO completion, prefetched tensors from first to last backward use, rebuilt tensors from rebuild to last use, and each op's transients. At the largest over-budget point, the resident rebuildable tensor with the smallest cost per freed byte becomes \recomp{}; rebuild chains are allowed. Excess that the write-out backlog explains is left to the runtime, which waits for the D2H engine there.

\para{Pass 4: replay and repair.}
The event model replays the optimizer step: the last micro-batch, which copies gradients and leaves the CPU's work to the first micro-batch of the next step, that first micro-batch, whose forward ops wait for their parameters, and a middle micro-batch for the other $G-2$. A late prefetch becomes a rebuild if that is cheaper than its lateness, otherwise a stream if its slowdown is cheaper; a stream that left its consumer waiting hands its cheapest tensor to recomputation; a forward op that waited for memory behind the write-out queue causes the cheapest recently written tensor to be rebuilt instead. If the forward pass waited for parameters longer than the all-kept step does, activation traffic slowed the CPU, and the cheapest offloaded tensors are rebuilt, about half the excess wait in rebuild time per round. The candidates of line~7 include Swap-plan's plans (no streaming) and recomputation alone, so \sys{} is never slower than either; we report it against them because the margin, not the ordering, is the result.

\para{Pass 5: the optimizer split.}
More GPU-resident layers shorten the boundary wait and shrink $M$ in every micro-batch; fewer do the reverse. The trade-off depends on the activation plan, so \sys{} replays complete plans for $k$ on the grid $\{0,1,2,4,8,12,\dots\}$, stops after two points more than 1\% slower than the best, and refines between the best point's neighbors. SuperOffload grid-searches the number of GPU-resident buckets for its workload, under the condition that the CPU's step and transfers stay hidden~\cite{lian2025superoffload}. Applying that condition to a step without activation traffic gives a \emph{states-only split}, the fewest layers that keep such a step from waiting; it ignores $M$.

\para{Cost.}
With $n$ saved tensors and $m$ operators (491 and 410 for Llama-13B at 16K tokens), Pass~1 sorts and checks a FIFO of at most $n$ copies per candidate, $O(n^2\log n)$; Pass~2 is linear after a sort; Pass~3 rebuilds the static profile after each tensor it marks, $O(nm)$ per mark; Pass~4 adds at most six replays per candidate, and Pass~5 multiplies everything by the grid points it visits.

\para{Runtime.}
Write-outs start when a tensor is produced and share the D2H engine, in FIFO order, with the gradient copies of an offloaded optimizer; the HBM buffer is released when the copy and the last forward reader are done, and a backward consumer that catches a write-out in flight cancels it. From the start of the backward pass the H2D engine serves, earliest deadline first and in 32\,MB pieces, the prefetches that fit (leaving room for the largest later allocation) and the stream chunks of the next four tasks. Without the admission condition, preemptive earliest-deadline-first order minimizes the maximum lateness on one channel~\cite{horn1974some}; with it, the order is a heuristic. Parameter uploads take the H2D engine only when no read-back is waiting. A streamed backward op runs as $\lceil S/C\rceil$ token chunks, chunk $j{+}1$ fetched into the free slot while chunk $j$ computes. In PyTorch this maps onto saved-tensor hooks, host buffers, two CUDA streams and token-chunked backward wrappers.

\para{Chunked consumers.}
Chunking changes only the order of the FP32 accumulation. A weight gradient is a sum over tokens, $dW=\sum_j X_j^{\top}dY_j$, accumulated into the same FP32 $dW$; $dX=dY\,W^{\top}$ never reads $X$. A FlashAttention-2 stream chunk is a contiguous range of the K/V blocks of the outer loop, so chunk boundaries fall on existing tiles. For managed memory, Forest~\cite{lin2025forest} tunes the driver's tree-based prefetcher to each object's access pattern; a chunked consumer's access order is known before it runs.

\para{Worked example.}
For the example of Section~\ref{sec:budget-example}, Pass~5 visits 16 values of $k$ and picks $k=17$, 42.0\,GB of budget. There, Pass~1 admits 196 tensors, 53.7\,GB, against a deficit of 67.3\,GB; Pass~2 would stream 0.5\,GB; Pass~3 covers the 55.6\,GB static peak with 13.7\,GB of rebuilds. The no-stream candidate, Swap-plan's plan, is as fast and is returned. In the replay a middle micro-batch takes 1206\,ms, the last 1231\,ms and the first of the next step 1774\,ms, of which it waits 568\,ms for parameters: 98.0\% of compute-only. Recompute reaches 97.0\% ($k=7$) and \sys{} with the states-only split 98.0\%. Planning for one $k$ takes 1517\,ms in Python, 16\% of it in 6 replays.

%% ===================================================================
\section{Experimental Setup}
\label{sec:setup}

\para{Model.}
An analytical, discrete-event model of one optimizer step on one GPU: a compute stream that runs forward ops, rebuilds, (possibly chunked) backward ops and the GPU-resident optimizer layers; a FIFO D2H engine; an H2D engine ordered by deadline across prefetch pieces and stream chunks; an LPDDR5X cap shared by both engines and the CPU, each getting the same fraction of its demand when they ask for more than $B_{mem}$ (CPU-first sharing is a sensitivity case); and an HBM budget covering saved, rebuilt and prefetched tensors, the window and per-op workspace. Engines lose 8\% (15\% on PCIe) when both are busy and pay 6\,$\mu$s (8\,$\mu$s) per transfer. Kernel times follow a roofline with datasheet peaks and sustained fractions (70\% for GEMMs, 55\%/42\% for FlashAttention forward/backward, 85\% of HBM bandwidth for memory-bound kernels; 65\%/50\%/38\% on Blackwell) plus 5\,$\mu$s per launch. With states offloaded, the last micro-batch copies each operator's FP32 weight gradient when its backward ends, the CPU runs Adam on it at 28\,B per parameter and 350\,GB/s of demand (175\,GB/s per GB200 GPU), the FP32 parameters are uploaded, and each forward op of the next step waits for its parameters; the GPU-resident layers' Adam step runs on the compute stream after the last backward op at 30\,B of HBM traffic per parameter. Hand-checkable toy cases match to the microsecond. Every number in this paper comes from this model, not from hardware; the baselines are re-implementations inside it. Throughput is relative to the compute-only time: every forward and backward kernel, no stalls, no recomputation and no exposed optimizer.

\para{Workloads and capacity.}
Table~\ref{tab:workloads} lists GPT-2 XL~\cite{radford2019gpt2} (tied embeddings) and Llama-2-style 7B and 13B models (RMSNorm, SwiGLU, no dropout, untied input embedding)~\cite{touvron2023llama2}, all BF16 with FlashAttention, one sequence per micro-batch. The output head is a fused linear-cross-entropy kernel over chunks of at most 4K tokens that computes the loss and the head's gradients in the forward pass and saves no logits~\cite{hsu2024liger}. We take HBM capacities in decimal GB (80, 96, 186), slightly below the GiB totals nvidia-smi reports. \emph{States in HBM}: BF16 weights and gradients plus a 1/8 shard of the FP32 optimizer state, as with ZeRO-style sharding over eight data-parallel ranks, 5.5\,B per parameter; the host carries only activations. \emph{States offloaded}: BF16 weights and the BF16 gradient-accumulation buffer on the GPU (4\,B per parameter), FP32 master weights and moments in LPDDR5X (12\,B per parameter), and $G=512\mathrm{K}/s$ micro-batches per optimizer step, 512K tokens per GPU (a 2M-token batch on four GPUs). Host capacity per GPU is 480\,GB on GH200, 120\,GB on a quad-node GH200, 240\,GB on GB200 and 256\,GB on the PCIe host, minus the optimizer states.

\begin{table}[t]
\centering
\caption{Workloads: layers, hidden size, heads; parameters (B); sequence lengths swept; saved activations per 1K tokens (GB); $f_{out}$ on H100-PCIe / GB200 at the middle length (Eq.~\ref{eq:fout}; 1.00 on both GH200 variants); share of saved bytes that is free / slow / at most $2C$ / not streamable on GH200 at the middle length (\%).}
\label{tab:workloads}
\footnotesize
\setlength{\tabcolsep}{1.8pt}
\begin{tabular}{@{}lcrcrcc@{}}
\toprule
Model & $L$, $h$, heads & par. & tokens & $A$/1K & $f_{out}$ & modes \\
\midrule
GPT-2 XL & 48, 1600, 25 & 1.56 & 32--128K & 2.69 & 0.63 / 0.61 & 47 / 41 / 6 / 6 \\
Llama-7B & 32, 4096, 32 & 6.74 & 16--64K & 4.33 & 0.59 / 0.57 & 41 / 52 / 0 / 6 \\
Llama-13B & 40, 5120, 40 & 13.02 & 8--32K & 6.78 & 0.53 / 0.51 & 41 / 52 / 0 / 6 \\
\bottomrule
\end{tabular}
\end{table}

\para{Policies.}
All run in the same model; with states offloaded, every policy gets the same split search (Pass~5). \emph{Checkpoint}: the fewest Transformer blocks rebuilt from their inputs that fit~\cite{chen2016sublinear}. \emph{Recompute}: selective recomputation~\cite{korthikanti2023reducing} by cost per freed byte, Pass~3 alone, replayed. \emph{Layer offload}: every saved tensor of the fewest lowest layers that make the plan fit is written out, as NeMo's CPU offloading does for a configurable number of layers~\cite{nvidia2025nemooffload}; we prefetch one layer ahead and let each layer wait for its tensors. \emph{Swap-plan}: a link-budget planner in the spirit of Capuchin~\cite{peng2020capuchin}, implemented as \sys{} without streaming (same candidates, recomputation alone included, and the same repairs). \emph{UVM} (states in HBM only): managed memory as an LRU cache over saved tensors; evictions are synchronous at the full D2H rate, migrations run at 40\% of the H2D rate plus 25\,$\mu$s per 16 pages of 2\,MB. These two rates are our assumptions, not GH200 measurements; oversubscribed UVM pays fault-handling and migration overheads that the link bandwidth alone does not predict~\cite{lin2025understanding}. \emph{\sys{}, states-only split}: \sys{} with the split of Pass~5 sized for a step without activation traffic. \emph{\sys{}}.

%% ===================================================================
\section{Results}
\label{sec:results}

\subsection{Model states in HBM}
\label{sec:res-main}
\begin{figure*}[t]
\centering
\includegraphics[width=\textwidth]{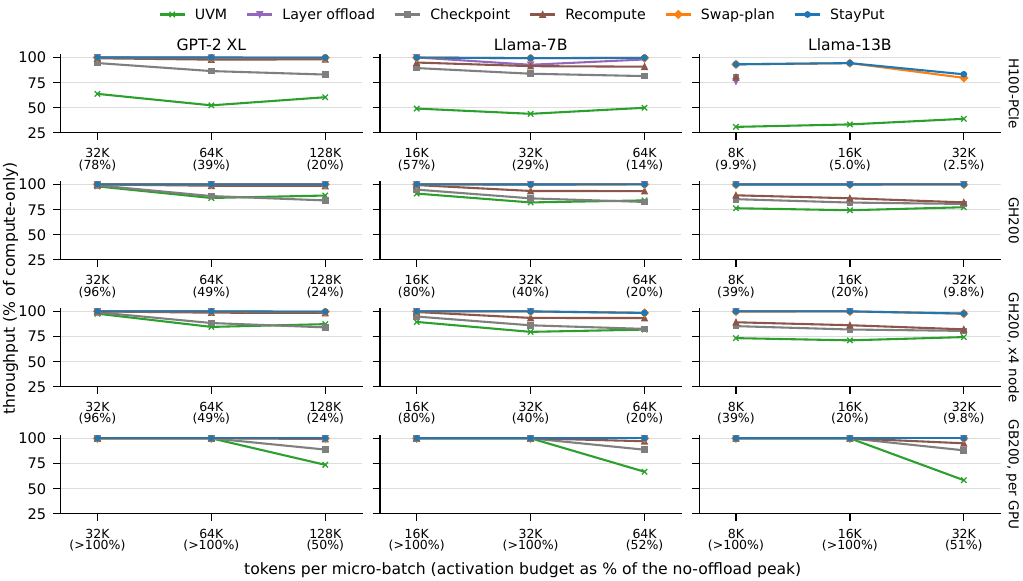}
\caption{Throughput relative to compute-only with model states in HBM, as the sequence length grows at real capacity. A missing point means the policy cannot fit; at budgets of 100\% or more nothing is offloaded.}
\label{fig:main}
\end{figure*}

Fig.~\ref{fig:main} sweeps the sequence length at real capacity with the optimizer states sharded in HBM; the parenthesis under each length is the budget as a share of the no-offload peak.

\para{Superchips.} On a GH200 and a GB200 GPU every explicit offloading policy keeps at least 99.7\% wherever HBM is short: \sys{} 99.9--100.0\%, Swap-plan 99.7--100.0\%, Layer offload 100.0\%. $f_{out}$ reaches the share of the peak that must leave HBM at every point, so even whole layers written out in order leave the engine time. A quad-node GPU has the engine time but not the host memory: at GPT-2 XL with 128K tokens, Llama-7B with 64K and Llama-13B with 32K about 200--260\,GB must leave HBM, more than its 120\,GB, so Layer offload does not fit and Swap-plan and \sys{} recompute what the host cannot hold (97.7--99.6\%). Recompute keeps 82.1--99.9\% and Checkpoint 80.5--99.0\% on superchips, because at long sequences the tensors worth dropping include attention outputs, whose rebuild is the attention forward pass. UVM keeps 58.3--98.0\%: in our model it pays a synchronous eviction at the D2H rate and a migration at 40\% of the H2D rate for every evicted tensor it touches. \sys{} and Swap-plan differ by at most 0.19 points on superchips.

\para{H100-PCIe.} The link binds. \sys{} keeps 83.2--99.9\%, Swap-plan 79.7--99.9\%, Recompute 80.4--99.2\% and Checkpoint 79.9--94.4\%; the last two fail for Llama-13B at 16K and 32K tokens (budgets of 5.0\% and 2.5\% of the peak), where at 2.5\% streaming gives \sys{} 3.5 points over Swap-plan (elsewhere at most 0.2). Layer offload, which writes out whole layers regardless of $f_{out}$, keeps 76.1\% for Llama-13B at 8K, where \sys{} keeps 93.1\%, and fails for Llama-13B at 16K and 32K tokens and for GPT-2 XL at 128K, whose whole layers would exceed the 256\,GB host. UVM keeps 30.9--63.7\%.

\subsection{The longest trainable sequence}
\label{sec:res-longest}
Table~\ref{tab:longest} doubles the sequence from 4K tokens until a policy no longer fits HBM or host memory and then bisects to 12.5\%, for the two Llama models and up to 512K tokens. Swap-plan and \sys{} fit the same length everywhere, up to 4.5$\times$ Recompute's on PCIe and 4.0$\times$ on superchips (at least 1.6$\times$ where the scan stops at 512K). At their limit they have filled the host memory, 254 of 256\,GB per GPU on the PCIe host, 479--480 of 480\,GB on GH200 and 237--238 of 240\,GB on GB200, and recompute the rest; Llama-13B on PCIe, with 5.4\,GB of HBM for activations, stops first. Layer offload fits less than Recompute on four of the six rows, because it neither recomputes nor chooses which tensors to write out.

\begin{table}[t]
\centering
\caption{Longest sequence (tokens, 12.5\% resolution, scan capped at 512K) that each policy fits at real capacity with model states in HBM.}
\label{tab:longest}
\footnotesize
\setlength{\tabcolsep}{2.4pt}
\begin{tabular}{@{}llrrrrr@{}}
\toprule
Platform & Model & Ckpt & Recomp & Layer & Swap & \sys \\
\midrule
H100-PCIe & Llama-7B & 88K & 96K & 64K & 288K & 288K \\
H100-PCIe & Llama-13B & 8K & 8K & 9K & 36K & 36K \\
\midrule
GH200 & Llama-7B & 120K & 128K & 120K & 416K & 416K \\
GH200 & Llama-13B & 32K & 32K & 36K & 128K & 128K \\
\midrule
GB200/GPU & Llama-7B & 320K & 320K & 80K & $\ge$512K & $\ge$512K \\
GB200/GPU & Llama-13B & 160K & 176K & 48K & 480K & 480K \\
\bottomrule
\end{tabular}
\end{table}

\subsection{Model states offloaded}
\label{sec:res-off}
\begin{figure*}[t]
\centering
\includegraphics[width=\textwidth]{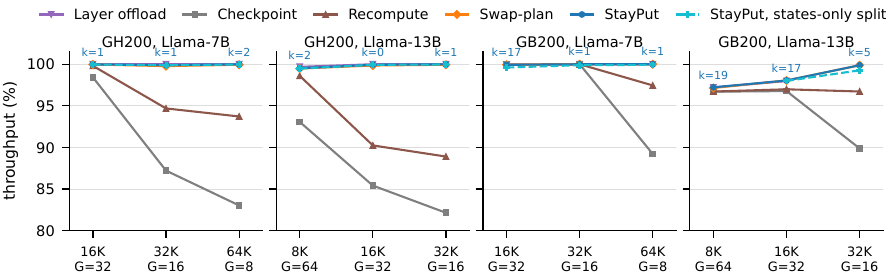}
\caption{Throughput with model states offloaded SuperOffload-style, 512K tokens per optimizer step ($G$ micro-batches). Each policy chooses its number $k$ of GPU-resident optimizer layers by replay; labels give \sys{}'s $k$. States-only split: Pass~5 sized for a step without activation traffic.}
\label{fig:offload}
\end{figure*}

Fig.~\ref{fig:offload} repeats the sweep for the two Llama models with SuperOffload-style state offload, 512K tokens per optimizer step, each policy with its own split.

\para{GH200.} The CPU's step is at most 1.32$\times$ a backward pass, so the split stays small (\sys{} keeps $k=0$--$2$ layers on the GPU), and the picture matches the HBM-resident case: offloading policies keep 99.5--100\%, Recompute 88.9--99.8\% and Checkpoint 82.2--98.4\%.

\para{GB200 (per GPU).} Here the split decides. For Llama-13B at 8K tokens ($G=64$) the CPU's step takes 6.1$\times$ a backward pass; the states-only split would keep the optimizer of so many layers that no HBM is left for activations, while the searched split keeps 19 layers and 97.2\%. At 16K tokens (Table~\ref{tab:breakdown}) \sys{} keeps 17 layers (42\,GB left for activations), writes out 53.7\,GB per micro-batch and waits 1.5\% of the step for parameters: 98.0\%. Recompute and Checkpoint, which cannot shrink activations as cheaply, keep fewer layers (7 and 3) and wait longer. At 32K tokens the backward pass outlasts the CPU's step and $k$ falls to 5. Across the GB200 points, \sys{} keeps 97.2--100\%, Swap-plan 97.1--100\% and Recompute 96.7--100.0\%; Layer offload does not fit Llama-13B at 32K, whose whole layers exceed the 83.8\,GB of host memory the optimizer states leave; with accumulation the boundary is one micro-batch in $G$, which is why the differences are small.

\begin{table}[t]
\centering
\caption{Llama-13B on a GB200 GPU at 16K tokens with states offloaded ($G=32$): throughput (\%), GPU-resident optimizer layers $k$, activation budget (GB), recomputation, parameter waits and other stalls (\% of compute-only), bytes written out per micro-batch (GB).}
\label{tab:breakdown}
\footnotesize
\setlength{\tabcolsep}{2.4pt}
\begin{tabular}{@{}lrrrrrrr@{}}
\toprule
Policy & Thr. & $k$ & $M$ & Rec. & Param. & Other & Out \\
\midrule
Checkpoint & 96.8 & 3 & 113 & 0.0 & 3.3 & 0.0 & 0.0 \\
Recompute & 97.0 & 7 & 93 & 0.5 & 2.6 & 0.0 & 0.0 \\
Layer offload & 98.0 & 14 & 57 & 0.0 & 1.9 & 0.1 & 53.3 \\
Swap-plan & 98.0 & 17 & 42 & 0.4 & 1.5 & 0.1 & 53.7 \\
\sys, states-only split & 98.0 & 20 & 27 & 1.0 & 0.9 & 0.1 & 53.7 \\
\sys & 98.0 & 17 & 42 & 0.4 & 1.5 & 0.1 & 53.7 \\
\bottomrule
\end{tabular}
\end{table}

\subsection{Accumulation and the host memory}
\label{sec:res-g}
\begin{figure}[t]
\centering
\includegraphics[width=\columnwidth]{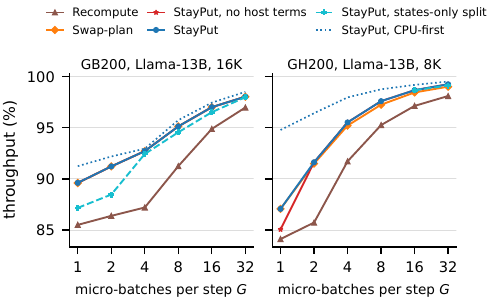}
\caption{Throughput against the micro-batches per optimizer step $G$ with states offloaded. No host terms: \sys{} without $B(t)$ and the parameter-wait repair. CPU-first: the LPDDR5X serves the CPU before the copy engines.}
\label{fig:gsweep}
\end{figure}

Fig.~\ref{fig:gsweep} varies the micro-batches per optimizer step $G$. For Llama-13B on a GB200 GPU at 16K tokens, \sys{} keeps 89.6\% at $G=1$ with $k=24$ and 98.0\% at $G=32$ with $k=17$: as the boundary is amortized, the split returns HBM to activations. The states-only split keeps $k=20$--$22$ and loses up to 2.8 points at small $G$; Recompute, which pays for the same HBM with rebuilds, keeps 85.5\% at $G=1$. For Llama-13B on a GH200 at 8K tokens the states-only split does not fit at all up to $G=8$, while \sys{} keeps $k=6$--$7$ layers, 2.8\,GB for a 54.6\,GB peak up to $G=16$, and 87.1--99.3\%.

The host memory binds inside the boundary. With 2.8\,GB of activation budget the GH200 writes out most of each micro-batch, and the copies take LPDDR5X bandwidth from the CPU's step; if the LPDDR5X served the CPU first, \sys{} would keep 94.8\% instead of 87.1\% at $G=1$, 7.7 points more, and on the GB200 GPU up to 1.6 points more. The host profile and the parameter-wait repair recover part of this, up to 2.0 points on the GH200 at $G=1$ and nothing on the GB200 GPU, because rebuilding a tensor to free LPDDR5X bandwidth costs compute too. A runtime that rate-limits activation copies while the CPU's step runs would get the CPU-first result without hardware support; we have not modeled one.

\subsection{Ablation, robustness and planning cost}
\label{sec:res-ablation}
Table~\ref{tab:ablation} removes one mechanism at a time. At the default accumulation, streaming, the host profile $B(t)$, the parameter-wait repair and the recomputation-only candidate move no point by more than 0.1 points; at $G=1$ only the repair moves one (0.5), but removing $B(t)$ and the repair together costs 2.0 on the GH200. With states in HBM streaming moves a superchip point by at most 0.2 points and the PCIe point at a 2.5\% budget by 3.5; streaming every chunkable tensor regardless of its consumer's threshold, without the fallback candidates, costs up to 10.1 points (1.8 on average), because slow consumers then run at the read-back rate. The split search is the mechanism that matters: with the states-only split Llama-13B does not fit a GB200 GPU at 8K tokens or a GH200 at 8K tokens and $G=1$, and where it fits it costs up to 2.5 points at $G=1$.

\para{Robustness.} Plans and splits made for the nominal CPU, replayed on a CPU 20\% slower or faster or on one whose steps start 5\% of the compute-only time late, stay within 0.6 points of \sys{} replanned for the perturbed machine at $G=4$ and match it at $G=32$ (Llama-13B, GB200, 16K tokens), and replanning never loses throughput: the parameter-wait repair acts only on waits beyond those of the all-kept step.

\para{Planning cost.} Over the 36 \sys{} runs of Fig.~\ref{fig:main}, planning takes a median of 0.72\,s and at most 3.9\,s in Python (Swap-plan: 0.61\,s); with states offloaded the split search repeats it for each $k$ it visits (16 in the worked example). Planning runs once per job.

\begin{table}[t]
\centering
\caption{Ablation: \sys{}'s mean throughput (\%) and the mean points lost when one mechanism is removed, over the points where both fit ($^*$: the variant does not fit some point; --: none). Removed: streaming (= Swap-plan), the host profile $B(t)$, the parameter-wait repair, the recomputation-only candidate, the split search (states-only split). Offloaded rows: Llama-13B at 8K--32K tokens (default $G$), at 16K on GB200 and 8K on GH200 ($G{=}1$); HBM rows: all three models.}
\label{tab:ablation}
\footnotesize
\setlength{\tabcolsep}{1.2pt}
\begin{tabular}{@{}lrrrrrr@{}}
\toprule
Scenario & \sys & no str. & no $B(t)$ & no rep. & no cand. & st.-only \\
\midrule
Offl., GH200, $G{=}1$ & 87.1 & 0.0 & 0.0 & 0.5 & 0.0 & -- \\
Offl., GB200/GPU, $G{=}1$ & 89.6 & 0.0 & 0.0 & 0.0 & 0.0 & 2.5 \\
Offl., GH200, def. $G$ & 99.8 & 0.1 & 0.0 & 0.0 & 0.0 & 0.0 \\
Offl., GB200/GPU, def. $G$ & 98.4 & 0.0 & 0.0 & 0.0 & 0.0 & 0.3$^*$ \\
HBM, H100-PCIe & 96.6 & 0.4 & n/a & n/a & 0.0 & n/a \\
HBM, GH200 & 100.0 & 0.1 & n/a & n/a & 0.0 & n/a \\
HBM, GH200 x4 & 99.5 & 0.0 & n/a & n/a & 0.0 & n/a \\
HBM, GB200/GPU & 100.0 & 0.0 & n/a & n/a & 0.0 & n/a \\
\bottomrule
\end{tabular}
\end{table}

\subsection{Below real capacity: floors and streaming}
\label{sec:res-floor}
\begin{figure}[t]
\centering
\includegraphics[width=\columnwidth]{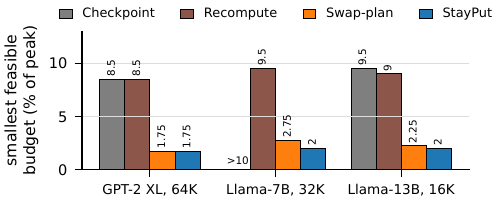}
\caption{Stress test: smallest budget (\% of the peak) at which each policy still fits on GH200 with states in HBM, searched downward from 10\%.}
\label{fig:floors}
\end{figure}

Real capacity never pushed a superchip budget below 9.8\% of the peak. To see where read-back HBM binds, Fig.~\ref{fig:floors} shrinks the budget at a fixed sequence length on GH200 with states in HBM, as if a larger model's states took the rest. Recompute stops at 8.5--9.5\% of the peak, Checkpoint at 8.5 and 9.5\% (it does not fit Llama-7B at 10\%): a rebuilt block still needs all its activations during its backward pass. Swap-plan reaches 1.75\%, 2.75\% and 2.25\%. \sys{} lowers the Llama floors to 2.0\% and 2.0\% by streaming K, V and the large GEMM inputs, and matches Swap-plan for GPT-2 XL, whose floor is set by bytes no read-back mode removes, the largest backward transient plus one layer's Q. Far above the floors streaming adds little (at most 0.3 points at 10\% of the peak); at 3\% it gives the Llama models 3.6 and 1.8 points (97.8\% and 99.1\% against 94.2\% and 97.3\%).

\subsection{Sensitivity}
\label{sec:res-sens}
\para{D2H bandwidth (a).} With states in HBM at real capacity, Swap-plan and \sys{} lose nothing down to 75\,GB/s of D2H for GPT-2 XL at 64K tokens and Llama-7B at 32K, and keep 99.6\% and 97.2\% at 25\,GB/s; Layer offload falls to 75.4\% and 65.7\% there. The quad node's 170\,GB/s therefore costs nothing at these lengths, because long sequences give the D2H engine a long forward pass; its 120\,GB host is what costs (Section~\ref{sec:res-main}).

\para{LPDDR5X (b) and CPU demand (c).} For Llama-13B on a GB200 GPU at 16K tokens ($G=32$), halving the GPU's LPDDR5X share to 125\,GB/s lowers \sys{} from 98.0\% to 95.0\% and Recompute from 97.0\% to 94.3\%; the rack-level estimate of 194\,GB/s would land between. A CPU half as fast (87.5\,GB/s of Adam demand) lowers them to 96.0\% and 93.5\%, a full Grace (350\,GB/s) raises them to 98.5\% and 97.9\%: the slower the CPU, the more HBM the split takes and the more the activation plan matters.

\para{Chunk size (d).} At 2.5\% of the peak, \sys{} keeps 97.1--97.5\% with 16--64\,MB chunks and 95.4\% with 256\,MB, whose 0.5\,GB window takes a fifth of the 2.7\,GB budget.

\begin{figure*}[t]
\centering
\includegraphics[width=\textwidth]{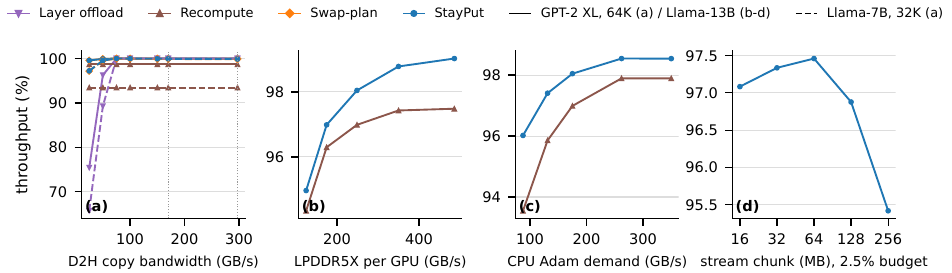}
\caption{Sensitivity: (a) D2H bandwidth on GH200, states in HBM (dotted: quad node and single GH200); (b) LPDDR5X bandwidth and (c) CPU Adam demand per GB200 GPU, Llama-13B at 16K tokens, states offloaded ($G=32$); (d) stream chunk size, Llama-13B at 16K tokens on GH200 at 2.5\% of the peak.}
\label{fig:sens}
\end{figure*}

\subsection{Limitations}
All results come from the model. The roofline ignores kernel fusion, cache effects of the window, interference between copies and kernels, and the TLB and page-table costs of system-allocated memory on Grace~\cite{fusco2024datamovement}. The CPU's Adam step is a constant demand calibrated only by GraceAdam's latency, and its 28\,B per parameter is our derivation; GB200 GPUs get fixed halves of the link, LPDDR5X and Grace, optimistic when both copy or run Adam at their shared optimizer boundary; UVM's migration rate and fault cost are assumptions; the host-fed chunked kernels are not implemented; we evaluate one GPU and leave data-parallel communication out of every policy alike.

%% ===================================================================
\section{Discussion}
\label{sec:discussion}

\para{When each mechanism matters.}
With model states in HBM, a superchip writes out in time what HBM cannot hold at long sequences, so explicit offloading, whole layers included, keeps almost all of the step wherever the host holds the offloaded bytes; what costs throughput is recomputing instead (up to 17.9 points), managed memory, or a PCIe link, where write-out-aware planning beats layer-granular offloading by up to 17.0 points. Once the superchip runs the optimizer, the CPU's critical path binds: on a GB200 GPU the split decides how much HBM activations get, and choosing it with the activation plan gains up to 2.8 points at small accumulation and decides whether Llama-13B fits at 8K tokens. During the boundary, serving the CPU first would be worth up to 7.7 points at $G=1$; planning against $B(t)$ with parameter-wait repair recovers at most 2.0. Streaming pays only at budgets of a few percent of the peak, below every superchip point at real capacity; on the PCIe H100 at 2.5\% it gives \sys{} 3.5 points.

\para{Tensor and pipeline parallelism.}
With tensor parallelism of degree $t$ and sequence parallelism, each GPU saves $34\,sbh/t$ bytes per layer and runs $1/t$ of the FLOPs, so $f_{out}$ and the stream intensities are unchanged; without sequence parallelism it saves $sbh(10+24/t)$~\cite{korthikanti2023reducing} and the replicated part lowers $f_{out}$. Pipeline parallelism keeps a micro-batch's activations until its backward pass, so the write-out window grows beyond $T_F$; PipeOffload finds that at least half and potentially all activations can then be offloaded with negligible overhead~\cite{wan2025pipeoffload}.

\para{FP8.}
FP8 GEMMs~\cite{micikevicius2022fp8} double the dense peak of Hopper~\cite{nvidia2023h100}. Saving activations in FP8 too halves $A$ and $T_F$ and leaves $f_{out}$ unchanged; the optimizer's bytes per parameter do not shrink, so the CPU's step grows relative to the backward pass and the split moves more layers to the GPU.

\para{Software and hardware paths.}
The measured inputs can come from framework hooks or a program analysis framework for accelerators such as PASTA~\cite{lin2026pasta} run over one step. On quad nodes, SM copy kernels move HBM to LPDDR5X at 374.3\,GB/s against 169.6\,GB/s for the copy engines~\cite{fusco2024datamovement}; a write-out kernel would raise $f_{out}$ at the price of SM time.

%% ===================================================================
\section{Related Work}
\label{sec:related}
\para{Swapping and recomputation.} vDNN~\cite{rhu2016vdnn}, SuperNeurons~\cite{wang2018superneurons} and SwapAdvisor~\cite{huang2020swapadvisor} swap activations over PCIe and FlashNeuron~\cite{bae2021flashneuron} to SSDs; checkpointing~\cite{chen2016sublinear}, Checkmate~\cite{jain2020checkmate}, DTR~\cite{kirisame2021dtr} and selective recomputation~\cite{korthikanti2023reducing} trade compute for memory; Capuchin~\cite{peng2020capuchin}, POFO~\cite{beaumont2021pofo} and POET~\cite{patil2022poet} combine the two under a link or energy budget, MegTaiChi~\cite{hu2022megtaichi} manages swapping and recomputation per tensor at run time, and MEMO~\cite{zhao2024memo} and PipeOffload~\cite{wan2025pipeoffload} target long-context and pipeline-parallel training. None of them chooses the optimizer split together with the activation plan.

\para{Superchips and tiered memory.} Schieffer et al.~\cite{schieffer2024gracehopper} and Fusco et al.~\cite{fusco2024datamovement} measure GH200's link, LPDDR5X and data movement; our GH200 constants come from the former and NVIDIA's tuning guide~\cite{nvidia2024gracetuning}. SuperOffload~\cite{lian2025superoffload} runs the optimizer on Grace and tunes its GPU-resident buckets; \sys{} chooses that split with the activation plan. AMD's MI300A shares one HBM pool between CPU and GPU~\cite{amd2023mi300a}, so it has no second tier to offload to. Memory management that coordinates a CPU and an accelerator over shared DRAM also arises in CPU--FPGA SoCs~\cite{du2022comprehensive}, and CXL servers place pages across tiers by access frequency (TPP~\cite{maruf2023tpp}) or pool part of a VM's memory (Pond~\cite{li2023pond}); \sys{} knows every access a step ahead.

\para{Managed memory and compression.} Oversubscribed UVM migrates on faults~\cite{lin2025understanding}; AutoUVM~\cite{lin2026autouvm} automates prefetching for LLMs under UVM oversubscription. Buddy Compression~\cite{choukse2020buddy} compresses GPU memory and keeps the bytes that do not fit in a larger buddy memory reached over NVLink.

%% ===================================================================
\section{Conclusion}
\label{sec:conclusion}
A 450\,GB/s link makes activation offloading nearly free on a superchip as long as the GPU keeps its model states: at real capacity and long sequences, planned offloading keeps 97.7--100\% of the compute-only step, recomputation alone loses up to 17.9 points, and planned offloading trains up to 4.0$\times$ longer sequences. It stops being free when the superchip also runs the optimizer: the lowest layers' Adam steps lie on the critical path between optimizer steps, and on a GB200 GPU the HBM that removes them is the HBM activations need. Superchip training systems should choose the optimizer split with the activation plan, as \sys{} does, not before it.

\bibliographystyle{IEEEtran}
\bibliography{references}

\end{document}